\documentclass{article}
\usepackage{graphicx} 
\usepackage{amsmath}
\usepackage{amssymb}
\usepackage{amsthm}
\usepackage{dsfont}
\usepackage{comment}
\usepackage{authblk}
\usepackage{multirow}
\usepackage{makecell}
\usepackage[round]{natbib}
\usepackage[a4paper, total={6in, 8.5in}]{geometry}
\usepackage{hyperref}
\hypersetup{colorlinks,linkcolor={black},citecolor={blue},urlcolor={black}}  

\newcommand{\pr}{\mathbb{P}}

\newcommand{\Ev}{\mathbb{E}}
\newcommand{\ind}{\mathds{1}}

\newcommand{\D}{\mathcal{D}}
\newcommand{\Zmi}{Z_{-i}}
\newcommand{\Zmij}{Z_{[n+1]\!\setminus\!\{i,j\}}}
\newcommand{\Q}{\mathcal{Q}}
\newcommand{\jp}{\mathrm{J+}}
\newcommand{\cc}{\mathrm{cc}}
\newcommand{\loo}{\mathrm{LOO}}
\newcommand{\wc}{\widehat{C}}
\newcommand{\unif}{\mathrm{Unif}}
\newcommand{\dcx}{\mathrm{dcx}}
\newtheorem{theorem}{Theorem}[section]
\newtheorem{corollary}[theorem]{Corollary}
\newtheorem{lemma}[theorem]{Lemma}
\newtheorem{proposition}[theorem]{Proposition}

\newtheorem{definition}[theorem]{Definition}

\newtheoremstyle{mystyle}
  {\topsep}
  {\topsep}
  {\normalfont}
  {}
  {\bfseries}
  {.}
  {.5em}
  {}
\theoremstyle{mystyle}
\newtheorem{remark}[theorem]{Remark}

\title{Jackknife+: new insights, extensions and merging}
\author{Matteo Gasparin}
\affil{Institute of Mathematics, EPFL}
\date{}

\begin{document}
\maketitle

\begin{abstract}
Jackknife+, introduced by \cite{barber2021}, is a method based on leave-one-out estimates that provides distribution-free prediction intervals with finite-sample coverage guarantees. In this work, we establish a connection between Jackknife+ and the notion of p$^*$-values \citep{wang2024testing}. This is not only of theoretical interest, but also leads to new extensions of the method. Randomization allows us to strengthen coverage guarantees or obtain smaller prediction sets without compromising validity. Interestingly, prediction sets obtained from different Jackknife+ procedures (e.g., Jackknife+ prediction sets obtained via different learning algorithms) can be combined without any loss in the coverage guarantee, a property not generally enjoyed by distribution-free methods beyond trivial aggregation schemes. 
\end{abstract}

\section{Introduction}
\label{sec:intro}
Conformal prediction provides a general framework for quantifying uncertainty in predictions. Given a training sample and the covariates of a new observation, it constructs a set of plausible responses with a prescribed marginal coverage guarantee. Under exchangeability, this guarantee holds in finite samples without specifying the data distribution or assuming that the underlying prediction model is correct. This ability to pair flexible prediction algorithms with rigorous coverage guarantees has made conformal prediction an important tool for predictive inference and uncertainty quantification \citep{vovk2005, lei2018}. The central idea is to measure the ``compatibility'' of a candidate response with the observed data through a nonconformity score, and to calibrate it by comparing it with the scores of the observed data.

Conformal procedures differ in how they calibrate this score, trading off computation and use of the data. Full conformal prediction scores the test point and the training points symmetrically, but requires refitting the model for every candidate response. Split conformal prediction fits the model only once, at the cost of reserving part of the sample for calibration rather than fitting. Procedures based on cross-validation, subsampling and leave-one-out fits lie between these two extremes \citep{vovk2015cross,kim2020,solari2022}. A prominent example is Jackknife+, introduced by \cite{barber2021}, which connects classical Jackknife ideas with distribution-free predictive inference.

Leave-one-out methods are ubiquitous in statistics, particularly for estimating the bias and the variance of an estimator and assessing its sensitivity to individual observations \citep{quenouille1956notes, tukey1958bias}. Jackknife+ applies this principle to prediction: each observation is scored using a model fitted without that observation, and the same fitted model is evaluated at the test covariates. While the classical Jackknife prediction set can suffer from severe undercoverage, \citet{barber2021} show that Jackknife+ guarantees marginal coverage of at least $1-2\alpha$ under exchangeability of the data points and requires no assumptions on the accuracy or stability of the fitted model.

In this paper, we revisit and extend Jackknife+ through its connection with hypothesis testing and measures of evidence. Indeed, both full and split conformal prediction can be understood as the inversion of permutation tests: for each candidate response, a conformal p-value assesses its compatibility with the observed data, and the prediction set contains the candidates for which the test does not reject \citep{lei2018, solari2022, tibshirani2026conformal}. We show that Jackknife+ admits an analogous interpretation in terms of p$^*$-values, a notion introduced by \cite{wang2024testing}: the comparison statistic defining the leave-one-out cross-conformal set is a p$^*$-value when evaluated at the true response. This connection is not only of theoretical interest, but also leads to practical improvements of the method. Through randomization, Jackknife+ can be made to achieve either stronger coverage guarantees or smaller prediction sets with the same guarantee. Moreover, procedures based on different prediction models can be combined without any additional coverage penalty, a property that generally does not hold for nontrivial combinations of arbitrarily dependent prediction sets.

\section{Jackknife+: characterization and improvements}\label{sec:j+main}
\subsection{Setup and notation}\label{subsec:setup}
Let $Z_i=(X_i,Y_i)\in\mathcal X\times\mathcal Y$, $i=1,\dots,n+1$, be exchangeable observations with common marginal distribution $P$. Given the training sample $Z_1,\dots,Z_n$ and the covariates $X_{n+1}$, the aim is to construct a prediction set that contains the response $Y_{n+1}$ with high probability.

The construction relies on a scoring function \(s=s(z;\D)\), which quantifies the nonconformity of an observation \(z=(x,y)\) relative to a reference sample \(\D\). Writing $\mathcal Z=\mathcal X\times\mathcal Y$, we take $(z,\D)\in\mathcal Z\times\left(\cup_{d\ge1}\mathcal Z^d\right)$, where $\D\in\mathcal Z^d$ is a sample of size $d$. We assume that \(s\) is invariant under permutations of the observations in \(\D\):
\begin{equation}\label{eq:score_fun}
s\big(z;\D\big)=s\big(z;\D^\pi\big),
\end{equation}
where \(\pi\) is any permutation of the index set \([d]:=\{1,\dots,d\}\), and \(\D^\pi\) denotes the corresponding permutation of \(\D\). In regression, a standard choice is the absolute residual $s(z;\D)=|y-\hat{\mu}(x;\D)|$, where $\hat{\mu}(\cdot;\D)$ is the regression function fitted to $\D$ by a given learning algorithm.

Throughout, $\Zmi=Z_{[n]\setminus\{i\}}$ denotes the sample obtained by removing the $i$-th observation from the training sample, and $\hat{\mu}_{-i}(x)=\hat{\mu}(x;\Zmi)$ is the corresponding leave-one-out regression estimate evaluated at $x$. For a list $a_1,\dots,a_k$ with order statistics $a_{(1)}\le\dots\le a_{(k)}$, define $\Q(\{a_i\}_{i=1}^k;\tau)=a_{(\lceil k\tau\rceil)}$ for $0<\tau\le1$, with the convention $\Q=-\infty$ for $\tau\le0$ and $\Q=+\infty$ for $\tau>1$. In the following, all terms like “increasing” and “decreasing” are in the non-strict sense.

\subsection{An introduction to Jackknife+}
We start by introducing the Jackknife+ method of \citet{barber2021}, which constructs prediction intervals in the regression setting, where $\mathcal{Y}=\mathbb{R}$. Based on the absolute-residual score $s(z;\D)=|y-\hat\mu(x;\D)|$, with leave-one-out residuals $s^{\mathrm{LOO}}_i=s(Z_i;Z_{-i})=|Y_i-\hat\mu_{-i}(X_i)|$, the method defines the prediction interval
\begin{equation}\label{eq:j+}
\begin{split}
\wc_{n,\alpha}^{\jp}(X_{n+1})=\bigg[-\Q\left(-\left\{\hat{\mu}_{-i}(X_{n+1})-s_i^{\mathrm{LOO}}\right\}_{i\in[n]}; (1-\alpha)(1+1/n)\right),\\
\Q\left(\left\{\hat{\mu}_{-i}(X_{n+1})+s_i^{\mathrm{LOO}}\right\}_{i\in[n]}; (1-\alpha)(1+1/n)\right)\bigg].
\end{split}
\end{equation}
Under exchangeability of the observations and symmetry of the learning algorithm, this interval satisfies the coverage guarantee
\begin{equation}\label{eq:covj+}
    1-2\alpha \leq \mathbb{P}\left\{Y_{n+1}\in\wc_{n,\alpha}^\jp(X_{n+1})\right\} \leq 1.
\end{equation}
By contrast, the ``naive'' Jackknife prediction interval, defined by
\[
\wc_{n,\alpha}^{\mathrm{J}}(X_{n+1})
=\hat\mu(X_{n+1};Z_{[n]}) \pm \Q(\{s_i^\mathrm{LOO}\}_{i\in [n]};(1-\alpha)),
\]
does not generally provide distribution-free coverage guarantees (i.e., for any exchangeable data distribution and any symmetric learning algorithm) and may suffer severe undercoverage \citep{barber2021,lei2018}.

To establish the coverage guarantee for Jackknife+, we first introduce the leave-one-out cross-conformal prediction set. For a general response space $\mathcal{Y}$ and for a general scoring function $s$, define
\begin{equation}\label{eq:cc}
\wc^\loo_{n,\alpha}(X_{n+1})
=\left\{
y\in\mathcal Y:
\sum_{i=1}^{n}
\ind\left\{
s((X_{n+1},y);\Zmi)>s(Z_i;\Zmi)
\right\}
<(1-\alpha)(n+1)
\right\}.
\end{equation}
Under exchangeability of the observations and symmetry of the scoring function, this set can be shown to satisfy
\begin{equation}\label{eq:cov_cc}
    \mathbb P\left\{Y_{n+1}\in\widehat C^\loo_{n,\alpha}(X_{n+1})\right\}\geq 1-2\alpha.
\end{equation}
The proof relies on a tournament argument that uses pairwise score comparisons and exchangeability to bound the probability of excluding the true response \citep{barber2021, angelopoulos2024book}. Specializing to the regression setting and choosing the absolute-residual score, it is possible to obtain $\wc^\loo_{n,\alpha}(X_{n+1})\subseteq\widehat C_{n,\alpha}^{\jp}(X_{n+1})$ \citep[Proposition 6.7]{angelopoulos2024book}. Consequently, the same coverage lower bound holds for the Jackknife+ prediction interval.

\subsection{A new perspective on Jackknife+}
As outlined in the introduction, both split and full conformal prediction can be interpreted as the inversion of tests assessing the compatibility of a candidate test point with the observed data. For each candidate response $y$, a conformal p-value quantifies this compatibility, and the prediction set contains the values $y$ for which the test does not reject \citep{lei2018}. This construction is often described as a test of the hypothesis $H_0: Y_{n+1} = y$, although what is formally tested is the exchangeability of the sample augmented with $(X_{n+1}, y)$ \citep{tibshirani2026conformal}. We develop a related perspective for Jackknife+ by connecting its calibration statistic to the notion of p$^*$-values \citep{wang2024testing}. 

We start by giving some definitions:
\begin{definition}
Let $Q_1$ and $Q_2$ be real-valued random variables. We say that $Q_1$ is dominated by $Q_2$ in the decreasing convex order, and write $Q_1 \le_{\mathrm{dcx}} Q_2$, if $\mathbb{E}[\varphi(Q_1)] \le \mathbb{E}[\varphi(Q_2)]$ for every decreasing convex function $\varphi:\mathbb{R}\to\mathbb{R}$
for which the expectations exist.
\end{definition}
\begin{definition}
    A random variable $P^* \in [0, \infty)$ is a p$^*$-value if $P^* \le_{\dcx} \unif(0,1)$.
\end{definition}
\begin{remark}
Let $U_0\sim\mathrm{Unif}(0,1)$. By definition, a p-value $P$ is stochastically larger than $U_0$, which is equivalent to $\mathbb{E}[\varphi(P)]\le\mathbb{E}[\varphi(U_0)]$ for every decreasing function $\varphi$. A p$^*$-value $P^*$ only requires this inequality for decreasing \emph{convex} functions. Hence every p-value is a p$^*$-value, but the converse need not hold.
\end{remark}
However, a p$^*$-value remains valid up to a factor of two: \citet{wang2024testing} indeed shows that if $P^*$ is a p$^*$-value then $\pr(P^*\!\le\!\alpha)\le2\alpha$. This bound suggests a connection with the $1-2\alpha$ coverage guarantee of Jackknife+ as we will see in what follows. To establish this connection, we rewrite the leave-one-out cross-conformal prediction set in \eqref{eq:cc} as
\[
\wc^\loo_{n,\alpha}(X_{n+1})=\left\{y \in \mathcal{Y}: \frac{1+\sum_{i=1}^n \ind\{s(Z_i;\Zmi) \ge s((X_{n+1},y);\Zmi)\}}{n+1} > \alpha\right\}.
\]
The following theorem establishes that the quantity compared with $\alpha$ is a p$^*$-value when evaluated at the true response $Y_{n+1}$. Proofs of the results are reported in Appendix \ref{sec:proof}.
\begin{theorem}\label{thm:pval}
    Let $Z_1,\dots,Z_{n+1}$ be exchangeable data points, and let $s:\mathcal{Z}\times\cup_{d\geq 1}\mathcal{Z}^d\to\mathbb{R}$ be a measurable scoring function satisfying \eqref{eq:score_fun}. Define
    \[
    p(y)= \frac{1+\sum_{i=1}^n \ind\{s(Z_i;\Zmi) \ge s((X_{n+1},y);\Zmi)\}}{n+1},
    \]
    then 
    $$p(Y_{n+1}) \le_{\dcx} \unif\left(\left\{\frac{1}{n+1},\dots,1\right\}\right).$$
    In particular, $p(Y_{n+1})$ is a p$^*$-value.
\end{theorem}
A related observation has recently been made by \citet{cheng2026rolling} for rolling conformal prediction, a method designed for sequentially trained models, whose calibration statistic is also shown to be a p$^*$-value. Their setting and
proof technique are different from ours: in rolling conformal prediction each observation is compared with the test point through a score trained only on the preceding observations, and the result is proved by induction on the sample size, whereas
here every comparison uses a single symmetric score fitted on all the other training points, and our argument rests on a counting argument. The coverage guarantee in \eqref{eq:cov_cc} follows immediately from the previous theorem.
\begin{corollary}\label{cor:coverage}
    Let $Z_1,\dots,Z_{n+1}$ be exchangeable data points, and let $s:\mathcal{Z}\times\cup_{d\geq 1}\mathcal{Z}^d\to\mathbb{R}$ be a measurable scoring function satisfying \eqref{eq:score_fun}. Then,
    \[
        \mathbb P\left\{Y_{n+1}\in\wc^\loo_{n,\alpha}(X_{n+1})\right\}\geq 1-2\alpha.
    \]
\end{corollary}
Thus far, we have given a new interpretation of Jackknife+ through its connection with p$^*$-values, and shown that its coverage guarantee is a direct consequence of this connection. This is not only of theoretical interest: as we discuss next, it also leads to practical improvements of the method.

\subsection{New results and improvements}
The coverage of Jackknife+ can vary substantially between $1-2\alpha$ and $1$: in practice, it is typically close to the nominal level $1-\alpha$, but it can also be close to one. This variability makes it difficult to assess the conservativeness of the method in a given setting. Nevertheless, Jackknife+ is often used in practice as if it guaranteed coverage of $1-\alpha$, even though adverse cases can yield coverage below this level, close to $1-2\alpha$. Indeed, the $1-2\alpha$ bound cannot be improved in general without further conditions, such as assumptions on the stability of the learning algorithm \citep{barber2021}.

To obtain a guaranteed coverage of at least $1-\alpha$, it suffices to replace the fixed threshold $\alpha$ with a suitably chosen random threshold independent of the data. Let 
$$U\sim\unif\left(\frac{1}{n+1}, \frac{\lfloor2\alpha(n+1)\rfloor}{n+1}\right)$$
and define the set 
\begin{equation}\label{eq:loou}
    \wc^{\loo}_{n,U}(X_{n+1})=\left\{y \in \mathcal{Y}: \frac{1+\sum_{i=1}^n \ind\{s(Z_i;\Zmi) \ge s((X_{n+1},y);\Zmi)\}}{n+1} > U\right\}.
\end{equation}
The random threshold $U$ has mean approximately $\alpha$, the fixed threshold used in \eqref{eq:cc}. Nevertheless, as the next result shows, the resulting prediction set has coverage at least $1-\alpha$, improving on the $1-2\alpha$ guarantee of \eqref{eq:cc}.
\begin{proposition}\label{prop:loou}
    Let $Z_1,\dots,Z_{n+1}$ be exchangeable data points, let $s:\mathcal{Z}\times\cup_{d\geq 1}\mathcal{Z}^d\to\mathbb{R}$ be a measurable scoring function satisfying \eqref{eq:score_fun} and let $U\sim\unif(\frac{1}{n+1}, \frac{\lfloor2\alpha(n+1)\rfloor}{n+1})$ be independent of all the data, with $\alpha \in [\frac{1}{n+1}, \frac{1}{2}]$. Then the set $\wc^{\loo}_{n,U}(X_{n+1})$ in \eqref{eq:loou} has coverage at least $1-\alpha$,
    \[
            \pr\left\{Y_{n+1}\in\wc^{\loo}_{n,U}(X_{n+1})\right\}\geq 1-\alpha.
    \]
\end{proposition}
\begin{remark}\label{rem:wang-threshold}
    \cite{wang2024testing} proposes to test a p$^*$-value against a random threshold $T$ with decreasing density
    and mean $\alpha$, and recommends $T \sim \unif(0, 2\alpha)$, which has the smallest variance among such
    thresholds. Using $T$ in \eqref{eq:loou} would also guarantee coverage $1-\alpha$, but with probability
    $\frac{1}{2\alpha(n+1)}$ we have $T < \frac{1}{n+1}$, and the prediction set equals $\mathcal{Y}$.
    The threshold $U$ avoids this undesirable event: it relies on the stronger fact that $p(Y_{n+1})$ is dominated in the decreasing convex order by the discrete uniform distribution on $\{\frac{1}{n+1}, \dots, 1\}$. The condition $\alpha \ge \frac{1}{n+1}$ is not restrictive: it only rules out the case in which
the set in \eqref{eq:cc} is trivially equal to $\mathcal{Y}$.
\end{remark}
The resulting randomized prediction set may be larger or smaller than its fixed-threshold counterpart, depending on the realized value of $U$. Nevertheless, its marginal coverage, averaged over both the data and the independent random threshold, is guaranteed to be at least $1-\alpha$. 

Alternatively, a different random threshold yields a prediction set contained in the original fixed-threshold set while retaining its coverage guarantee of at least $1-2\alpha$. Specifically, let $V\sim\unif(\alpha,2\alpha)$ be independent of all the data, and define
\begin{equation}\label{eq:loov}
   \wc^{\loo}_{n,V}(X_{n+1})=\left\{y \in \mathcal{Y}: \frac{1+\sum_{i=1}^n \ind\{s(Z_i;\Zmi) \ge s((X_{n+1},y);\Zmi)\}}{n+1} > V\right\}. 
\end{equation}
The following result establishes that this randomized prediction set has marginal coverage at least $1-2\alpha$ and is contained in $\wc^{\loo}_{n,\alpha}(X_{n+1})$ for every realization of the data and $V$.
\begin{proposition}\label{prop:loov}
    Let $Z_1,\dots,Z_{n+1}$ be exchangeable data points, let $s:\mathcal{Z}\times\cup_{d\geq 1}\mathcal{Z}^d\to\mathbb{R}$ be a measurable scoring function satisfying \eqref{eq:score_fun} and let $V\sim \unif(\alpha,2\alpha)$ be independent of all the data with $\alpha \in (0,1/2]$. Then the set $\wc^{\loo}_{n,V}(X_{n+1})$ in \eqref{eq:loov} has coverage at least $1-2\alpha$,
    \[
            \mathbb P\left\{Y_{n+1}\in\wc^{\loo}_{n,V}(X_{n+1})\right\}\geq 1-2\alpha,
    \]
    and it holds that $\wc^{\loo}_{n,V}(X_{n+1}) \subseteq \wc^{\loo}_{n,\alpha}(X_{n+1})$.
\end{proposition}
Proposition~\ref{prop:loov} is based on the following observation about p$^*$-values: the ``deterministic'' test that compares a p$^*$-value with $\alpha$ and has level $2\alpha$ is inadmissible once randomization is allowed. As shown in Lemma \ref{lemma:forpr}, replacing $\alpha$ with the random threshold $V$ preserves the level $2\alpha$ and yields a uniformly more powerful test. This differs in spirit from the randomized test of \citet{wang2024testing}, which controls the type I error at level $\alpha$ rather than $2\alpha$, but whose threshold can fall below $\alpha$ and therefore does not uniformly improve on the deterministic test.

It remains to connect the sets in \eqref{eq:loou} and \eqref{eq:loov} with the Jackknife+ method of \cite{barber2021}.
\begin{proposition}\label{prop:jpp}
    Let $Z_1,\dots,Z_{n+1}$ be exchangeable data points, let $\mathcal Y = \mathbb R$, and let $s:\mathcal{Z}\times\cup_{d\geq 1}\mathcal{Z}^d\to\mathbb{R}$ be a scoring function defined as 
    \[
    s(z;\D)=|y-\hat{\mu}(x;\D)|,
    \]
    where $\hat\mu$ is a regression algorithm that does not depend on the order of the observations in $\D$.
    Let $U \sim \unif(\frac{1}{n+1},\frac{\lfloor 2\alpha(n+1)\rfloor}{n+1})$ and $V\sim \unif(\alpha,2\alpha)$ be random variables independent of all the data with $\alpha \in [\frac{1}{n+1},\frac{1}{2}]$. Then the intervals
    \begin{equation}
    \begin{split}
    \wc_{n,U}^{\jp}(X_{n+1})=\bigg[-\Q\left(-\left\{\hat{\mu}_{-i}(X_{n+1})-s_i^{\mathrm{LOO}}\right\}_{i\in[n]}; (1-U)(1+1/n)\right),\\
    \Q\left(\left\{\hat{\mu}_{-i}(X_{n+1})+s_i^{\mathrm{LOO}}\right\}_{i\in[n]}; (1-U)(1+1/n)\right)\bigg],
    \end{split}
    \end{equation}
    and 
    \begin{equation}
    \begin{split}
    \wc_{n,V}^{\jp}(X_{n+1})=\bigg[-\Q\left(-\left\{\hat{\mu}_{-i}(X_{n+1})-s_i^{\mathrm{LOO}}\right\}_{i\in[n]}; (1-V)(1+1/n)\right),\\
    \Q\left(\left\{\hat{\mu}_{-i}(X_{n+1})+s_i^{\mathrm{LOO}}\right\}_{i\in[n]}; (1-V)(1+1/n)\right)\bigg],
    \end{split}
    \end{equation}
    are such that 
    \[
        \mathbb P\left\{Y_{n+1}\in\widehat C^\jp_{n,U}(X_{n+1})\right\}\geq 1-\alpha, \quad \mathrm{and} \quad  \mathbb P\left\{Y_{n+1}\in\widehat C^\jp_{n,V}(X_{n+1})\right\}\ge 1-2\alpha,
    \]
    in addition, $\widehat C^\jp_{n,V}(X_{n+1}) \subseteq \widehat C^\jp_{n,\alpha}(X_{n+1})$.
\end{proposition}
The p$^*$-value perspective thus provides new insights and, through randomization, leads to prediction sets with either stronger guarantees or smaller size. A possible objection to randomization is that two analysts working with the same data may obtain different prediction sets. This concern is less severe in the present context. Many learning algorithms are themselves randomized, for instance through stochastic gradient descent, random initialization or bootstrap sampling in random forests. Likewise, other conformal methods, such as split and cross-conformal prediction, depend on a random partition of the data. The external randomization therefore adds a further source of variability to procedures that, in most applications, are already random. 

\section{Combining Jackknife+ prediction sets}\label{sec:merg}
As discussed in the Introduction, conformal prediction is model-agnostic: under exchangeability, its coverage guarantees hold regardless of the accuracy of the underlying predictor. One can therefore construct several individually valid prediction sets from different learning algorithms and combine them into a single set, thereby avoiding committing to one algorithm in advance. Many such procedures work by combining the associated conformal p-values, which are typically arbitrarily dependent because they are computed from the same observations \citep{vovk2015cross}. Preserving coverage in this process is therefore generally nontrivial \citep[see, for example,][]{cherubin2019,yang2024selection,gasparin2024merging,xu2026aggregating}. In particular, even simple combination rules such as taking the arithmetic mean or the median require a multiplicative correction factor of two \citep{vovk2022,ruger1978}, whereas taking the minimum requires a Bonferroni correction by a factor equal to the number of p-values. For prediction sets, these corrections translate into a weaker coverage guarantee for the combined set, unless the individual sets are constructed at correspondingly more stringent levels.

For Jackknife+, the p$^*$-value perspective provides a way to combine procedures without this additional cost. Since p$^*$-values are closed under convex combinations, averaging the calibration statistics preserves the same $1-2\alpha$ coverage guarantee as for an individual procedure. We use this property to construct combined prediction sets based on different scoring functions, without introducing any additional multiplicative factor in the miscoverage bound. 

We work in the setting of Section \ref{subsec:setup}, extended to accommodate $m$ distinct scoring functions $s_j$, $j=1,\dots,m$. These functions are typically derived from $m$ different learning algorithms $\hat{\mu}_j$. For each $j$, we write $\hat{\mu}_{-i,j}(x)=\hat{\mu}_j(x;Z_{-i})$ for the prediction at $x$ obtained by fitting the $j$-th algorithm to the data with the $i$-th observation removed. When $s_j(z;\D)=|y-\hat\mu_j(x;\D)|$, we write $s^{\mathrm{LOO}}_{i,j}=|Y_i-\hat\mu_{-i,j}(X_i)|$. We define the merged leave-one-out conformal prediction set as
\begin{equation}\label{eq:mloo}
    \wc^{\loo,m}_{n,\alpha}(X_{n+1})=\left\{y \in \mathcal{Y}: \frac 1m\sum_{j=1}^m\frac{1+\sum_{i=1}^n \ind\{s_j(Z_i;\Zmi) \ge s_j((X_{n+1},y);\Zmi)\}}{n+1} > \alpha\right\}.
\end{equation}
The next theorem formalizes the fact that the set in \eqref{eq:mloo} maintains coverage at level $1-2\alpha$.
\begin{theorem}\label{thm:covm}
    Let $Z_1,\dots,Z_{n+1}$ be exchangeable data points, and let $s_j:\mathcal{Z}\times\cup_{d\geq 1}\mathcal{Z}^d\to\mathbb{R}$ be measurable scoring functions satisfying \eqref{eq:score_fun}. Then,
    \[
        \mathbb P\left\{Y_{n+1}\in\wc^{\loo,m}_{n,\alpha}(X_{n+1})\right\}\geq 1-2\alpha.
    \]
\end{theorem}
Computing the prediction set defined above requires evaluating all $m$ scoring functions at each candidate response $y \in \mathcal{Y}$. Its connection to the Jackknife+ construction, however, suggests the following alternative:
\begin{equation}\label{eq:j+m}
\begin{split}
\wc_{n,\alpha}^{\jp,m}(X_{n+1})=\bigg[&
-\Q\left(-\left\{\hat{\mu}_{-i,j}(X_{n+1})-s_{i,j}^{\mathrm{LOO}}\right\}_{i\in[n],j\in[m]}; (1-\alpha)(1+1/n)\right),\\
&\Q\left(\left\{\hat{\mu}_{-i,j}(X_{n+1})+s_{i,j}^{\mathrm{LOO}}\right\}_{i\in[n],j\in[m]}; (1-\alpha)(1+1/n)\right)\bigg].
\end{split}
\end{equation}
This interval can be computed directly from the leave-one-out predictions and scores, without evaluating the scoring functions at each candidate response. The following proposition shows that it contains $\wc_{n,\alpha}^{\loo,m}(X_{n+1})$ and therefore inherits its coverage guarantee.
\begin{proposition}\label{prop:j+m}
Let $Z_1,\dots,Z_{n+1}$ be exchangeable data points, let $\mathcal Y = \mathbb R$, and let $s_j:\mathcal{Z}\times\bigcup_{d\geq 1}\mathcal{Z}^d\to\mathbb{R}$, $j\in[m]$, be measurable scoring functions defined as $s_j(z;\D)=|y-\hat{\mu}_j(x;\D)|$, where $\hat{\mu}_j$ is a regression algorithm that does not depend on the order of the data points in $\D$. Then,
\[
\wc_{n,\alpha}^{\loo,m}(X_{n+1})
\subseteq
\wc_{n,\alpha}^{\jp,m}(X_{n+1}),
\]
and
\[
\mathbb{P}\left\{Y_{n+1}\in\wc^{\jp,m}_{n,\alpha}(X_{n+1})\right\}
\geq 1-2\alpha.
\]
\end{proposition}
The merged sets in \eqref{eq:mloo} and \eqref{eq:j+m} give equal importance to the $m$ scoring functions. In Appendix~\ref{sec:wmerg}, we extend these constructions to weighted averages of the statistics $P_j(y)$ with data-independent weights $w_1,\dots,w_m$, and we show that the resulting prediction sets retain coverage at least $1-2\alpha$.
\begin{remark}\label{rem:ext_cm}
The randomized improvements in Section~\ref{sec:j+main} extend directly to the combined prediction sets $\wc_{n,\alpha}^{\loo,m}$ and $\wc_{n,\alpha}^{\jp,m}$. Indeed, each of the $m$ statistics is dominated in the decreasing convex order by the discrete uniform distribution on $\{\frac{1}{n+1},\dots,1\}$ (Theorem~\ref{thm:pval}), and this order is preserved under convex combinations (Lemma~\ref{lemma:dcx-avg}); hence their average is also dominated by it, and in particular it is a p$^*$-value.
Replacing the fixed threshold $\alpha$ with an independent random
threshold $U\sim\mathrm{Unif}\bigl(\frac{1}{n+1},\frac{\lfloor 2\alpha(n+1)\rfloor}{n+1}\bigr)$ yields coverage
of at least $1-\alpha$. Alternatively, using $V\sim\mathrm{Unif}(\alpha,2\alpha)$ yields sets contained in their fixed-threshold counterparts while preserving coverage of at least $1-2\alpha$. These guarantees hold for both constructions, since the combined LOO set is contained in the corresponding Jackknife+ set at every fixed threshold. We omit the explicit expressions, as the constructions and guarantees are analogous to those in Section~\ref{sec:j+main}.
\end{remark}

\section{Empirical results}
\paragraph{Linear regression with growing dimension.} We first compare the Jackknife+ prediction intervals in a simulated regression setting, using least squares as the underlying prediction method as done in \cite{barber2021}. We fix $\alpha=0.1$ and the training sample size at $n=100$, and consider dimensions $p\in\{5,10,\ldots,200\}$. For each dimension, we generate i.i.d. observations according to
\[
X_i\sim\mathcal{N}(0,I_p),
\qquad
Y_i\mid X_i\sim\mathcal{N}(X_i^\top\beta,1),
\]
where $\beta=\sqrt{10}\,w$ and $w$ is drawn uniformly from the unit sphere in $\mathbb{R}^p$.
Given a training sample, the fitted regression function is $\hat{\mu}(x)=x^\top\hat{\beta}$, where
\[
\hat{\beta}=X_{\mathrm{mat}}^\dagger Y_{\mathrm{vec}}.
\]
Here, $X_{\mathrm{mat}}$ is the $n\times p$ design matrix, $Y_{\mathrm{vec}}$ is the response vector, and $\dagger$ denotes the Moore–Penrose pseudoinverse. This yields the minimum Euclidean norm least-squares solution when the system is underdetermined.

In each replication, we draw one independent test observation from the same distribution and record, for each method, whether its response falls within the prediction interval, along with the interval’s width. Marginal coverage and mean interval width are then estimated across $2000$ replications for each dimension $p$. 

\begin{figure}
    \centering
    \includegraphics[width=\linewidth]{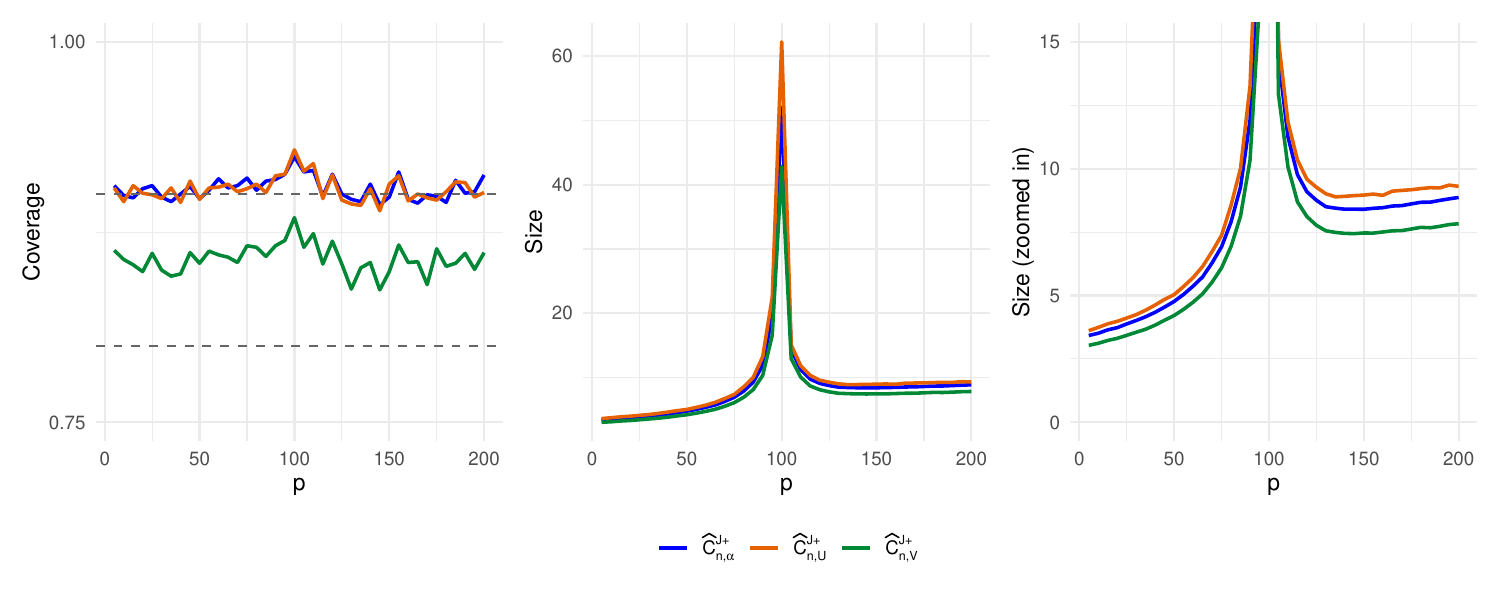}
    \caption{Empirical coverage and size of the sets
$\widehat{C}_{n,\alpha}^{\jp}$, $\widehat{C}_{n,U}^{\jp}$, and $\widehat{C}_{n,V}^{\jp}$. The dashed horizontal lines in the coverage plot mark $1-\alpha$ and $1-2\alpha$, for $\alpha=0.1$. The sets $\widehat{C}_{n,\alpha}^{\jp}$ and
$\widehat{C}_{n,V}^{\jp}$ have guaranteed coverage of at least $1-2\alpha$, while $\widehat{C}_{n,U}^{\jp}$ has guaranteed coverage of at least $1-\alpha$.}
    \label{fig:ols}
\end{figure}

The results are reported in Figure \ref{fig:ols}. The sets $\wc_{n,U}^\jp(X_{n+1})$ are slightly larger than the standard Jacknife+ sets but they guarantee coverage at level $1-\alpha$. The sets $\wc_{n,V}^\jp(X_{n+1})$ are smaller than the standard Jackknife+ prediction intervals and maintain coverage above $1-2\alpha$.

\paragraph{Merging least-squares fits based on different covariates.}
To illustrate the merged Jackknife+ set introduced in Section~\ref{sec:merg}, we combine $m  =  4$ least-squares predictors, each fitted on a different set of covariates. We fix $\alpha  =  0.1$, $n  =  200$ and $n_{\mathrm{test}}  =  100$. In each replication, we draw a vector of $p = 10$ relevant covariates $X_i  \sim  \mathrm{Unif}\big((0,3)^{p}\big)$ and $Y_i  \mid  X_i \sim \mathcal{N}(X_i^\top \beta, 1)$, where $\beta$ is drawn uniformly from the unit sphere in $\mathbb{R}^{p}$. The $j$-th predictor has access to the relevant covariates together with $10$ additional irrelevant covariates, drawn from the same distribution and independently across predictors. Hence, all predictors share the relevant information, but each one is perturbed by its own noise covariates. For each $j$, the fitted regression function is the least-squares fit.

We compare the merged Jackknife+ interval
$\widehat{C}^{\mathrm{J+},m}_{n,\alpha}(X_{n+1})$  with two alternative procedures for combining the individual Jackknife+ intervals: the majority vote, which takes all points contained in more than half of the input sets \citep{cherubin2019,gasparin2024merging} and the intersection. To guarantee coverage of at least $1-2\alpha$ for the combined sets, the individual Jackknife+ intervals are constructed at level $\alpha/2$ for the majority vote and at level $\alpha/m = \alpha/4$ for the Bonferroni (intersection) method.

\begin{figure}
    \centering
    \includegraphics[width=\linewidth]{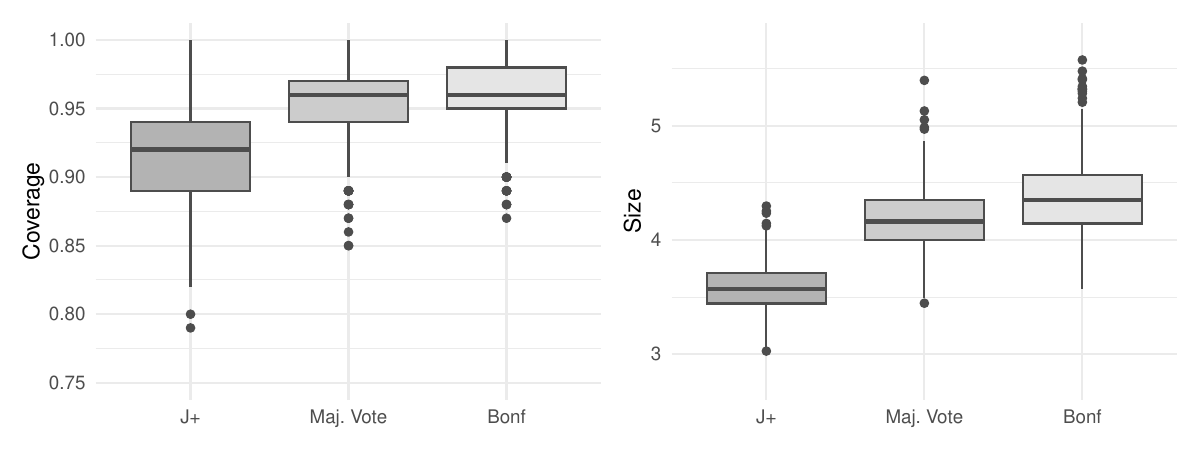}
\caption{Empirical coverage and size of the combined prediction sets obtained
via the merged Jackknife+, the majority vote and the Bonferroni intersection.
The individual Jackknife+ intervals are based on least-squares fits trained on
different sets of covariates and are then combined using each of these methods.}
    \label{fig:merge}
\end{figure}

In each replication, we generate a training sample of size $n$ and
$n_{\mathrm{test}}$ independent test points from the same distribution. Empirical coverage and size are obtained by averaging over test points across $1000$ replications. The results are reported in Figure~\ref{fig:merge}: all procedures maintain
coverage of at least $1 - 2\alpha$, while the merged Jackknife+ interval is consistently smaller than both the majority-vote and the intersection sets.

\section{Discussion}
We have revisited Jackknife+ \citep{barber2021} and shown that the statistic defining the leave-one-out cross-conformal set is a p$^*$-value when evaluated at the true response \citep{wang2024testing}. This places Jackknife+ within the hypothesis-testing view of conformal prediction: just as full, split and cross-conformal prediction invert tests based on conformal p-values,
the Jackknife+ set can be obtained by inverting a test based on a p$^*$-value, and its $1-2\alpha$ coverage guarantee follows directly from the fact that p$^*$-values are valid up to a factor of two.

This connection is not only interesting for theoretical purposes: it also produces randomized variants of Jackknife+ that guarantee coverage of at least $1-\alpha$ or produce smaller sets while retaining the $1-2\alpha$ guarantee. It also allows Jackknife+ sets built on different prediction algorithms to be merged without weakening the coverage guarantee. In Appendix~\ref{app:cv}, we show that the same perspective extends to $K$-fold cross-conformal prediction, and we relate our randomized construction to the randomized cross-conformal set of \cite{gasparin2025improving}: randomizing the p$^*$-value representation, rather than the average of the fold-wise p-values, yields a different set that remains valid in the leave-one-out regime, where their bound is uninformative.

In Appendix~\ref{sec:wmerg}, we extend the merged procedure to weighted averages with data-independent weights. A natural extension for future work is to allow the weights to depend on the data, for instance by assigning larger weights to more accurate predictors, without losing the coverage guarantee. A promising direction is to extend methods built on conformal p-values \citep[e.g.,][]{bates2023testing, gazin25} to the leave-one-out p$^*$-values introduced here.

\paragraph*{Acknowledgment.}
The author is grateful to Rina Foygel Barber, Aaditya Ramdas, and Yusuf Sale for helpful discussions and insightful comments.
\paragraph*{AI disclosure.}
An AI model was used during the preparation of this manuscript to assist with language editing, coding, exploring extensions, and checking and simplifying mathematical arguments. The author takes responsibility for all content.\bibliography{biblio.bib}

@book{vovk2005,
  title={Algorithmic Learning in a Random World},
  author={Vovk, Vladimir and Gammerman, Alexander and Shafer, Glenn},
  year={2005},
  publisher={Springer}
}

@article{lei2018,
author = {Lei, Jing and G’Sell, Max and Rinaldo, Alessandro and  Tibshirani, Ryan J. and Wasserman, Larry},
title = {Distribution-Free Predictive Inference for Regression},
journal = {Journal of the American Statistical Association},
volume = {113},
number = {523},
pages = {1094-1111},
year = {2018},
publisher = {Taylor & Francis},
eprint = {https://doi.org/10.1080/01621459.2017.1307116}
}

@article{ruger1978,
  title={Das maximale signifikanzniveau des Tests:``{L}ehne ${H}_0$ ab, wenn $k$ unter $n$ gegebenen tests zur ablehnung f{\"u}hren”},
  author={R{\"u}ger, Bernhard},
  journal={Metrika},
  volume={25},
  pages={171--178},
  year={1978},
  publisher={Springer}
}

@article{barber2021,
author = {Rina Foygel Barber and Emmanuel J. Cand{\`e}s and Aaditya Ramdas and Ryan J. Tibshirani},
title = {{Predictive inference with the jackknife+}},
volume = {49},
journal = {The Annals of Statistics},
number = {1},
publisher = {Institute of Mathematical Statistics},
pages = {486 -- 507},
year = {2021}
}

@article{vovk2020,
  title={Combining p-values via averaging},
  author={Vovk, Vladimir and Wang, Ruodu},
  journal={Biometrika},
  volume={107},
  number={4},
  pages={791--808},
  year={2020},
  publisher={Oxford University Press}
}

@article{solari2022,
title = {Multi-split conformal prediction},
journal = {Statistics \& Probability Letters},
volume = {184},
pages = {109395},
year = {2022},
issn = {0167-7152},
author = {Aldo Solari and Vera Djordjilović}
}

@article{yang2024selection,
  title={Selection and aggregation of conformal prediction sets},
  author={Yang, Yachong and Kuchibhotla, Arun Kumar},
  journal={Journal of the American Statistical Association},
  pages={1--13},
  year={2024},
  publisher={Taylor \& Francis}
}

@article{cherubin2019,
  title={Majority vote ensembles of conformal predictors},
  author={Cherubin, Giovanni},
  journal={Machine Learning},
  volume={108},
  number={3},
  pages={475--488},
  year={2019},
  publisher={Springer}
}

@article{ruschendorf1982,
 author = {Ludger Rüschendorf},
 journal = {Advances in Applied Probability},
 number = {3},
 pages = {623--632},
 publisher = {Applied Probability Trust},
 title = {Random Variables with Maximum Sums},
 urldate = {2024-01-29},
 volume = {14},
 year = {1982}
}

@article{vovk2022,
author = {Vladimir Vovk and Bin Wang and Ruodu Wang},
title = {{Admissible ways of merging p-values under arbitrary dependence}},
volume = {50},
journal = {The Annals of Statistics},
number = {1},
publisher = {Institute of Mathematical Statistics},
pages = {351--375},
year = {2022}}

@article{wang2024testing,
  title={Testing with p*-values: Between p-values, mid p-values, and e-values},
  author={Wang, Ruodu},
  journal={Bernoulli},
  volume={30},
  number={2},
  pages={1313--1346},
  year={2024},
  publisher={Bernoulli Society for Mathematical Statistics and Probability}
}

@article{vovk2015cross,
  title={Cross-conformal predictors},
  author={Vovk, Vladimir},
  journal={Annals of Mathematics and Artificial Intelligence},
  volume={74},
  pages={9--28},
  year={2015},
  publisher={Springer}
}

@article{kuchibhotla2020,
  title={Exchangeability, conformal prediction, and rank tests},
  author={Kuchibhotla, Arun Kumar},
  journal={arXiv preprint arXiv:2005.06095},
  year={2020}
}

@InProceedings{vovk2018,
  title = 	 {Cross-conformal predictive distributions},
  author = 	 {Vovk, Vladimir and Nouretdinov, Ilia and Manokhin, Valery and Gammerman, Alexander},
  booktitle = 	 {Proceedings of the Seventh Workshop on Conformal and Probabilistic Prediction and Applications},
  pages = 	 {37--51},
  year = 	 {2018},
  volume = 	 {91},
  series = 	 {Proceedings of Machine Learning Research},
  month = 	 {11--13 Jun},
  publisher =    {PMLR}
}

@article{gasparin2024merging,
  title={Merging uncertainty sets via majority vote},
  author={Gasparin, Matteo and Ramdas, Aaditya},
  journal={arXiv preprint arXiv:2401.09379},
  year={2024}
}

@article{kim2020,
  title={Predictive inference is free with the jackknife+-after-bootstrap},
  author={Kim, Byol and Xu, Chen and Barber, Rina},
  journal={Advances in Neural Information Processing Systems},
  volume={33},
  pages={4138--4149},
  year={2020}
}

@article{angelopoulos2024book,
  title={Theoretical foundations of conformal prediction},
  author={Angelopoulos, Anastasios N and Barber, Rina Foygel and Bates, Stephen},
  journal={arXiv preprint arXiv:2411.11824},
  year={2024}
}

@article{tibshirani2026conformal,
  title={Conformal Prediction Through the Lens of Hypothesis Testing: Universality, Impossibility, and Optimality},
  author={Tibshirani, Ryan J and Barber, Rina Foygel and Ramdas, Aaditya},
  journal={arXiv preprint arXiv:2608.27310},
  year={2026}
}

@book{shaked2007stochastic,
  title={Stochastic orders},
  author={Shaked, Moshe and Shanthikumar, J George},
  year={2007},
  publisher={Springer}
}

@article{cheng2026rolling,
  title={Rolling Conformal Prediction in Sequential Model Training},
  author={Cheng, Chen and Liang, Ruiting and Barber, Rina Foygel},
  journal={arXiv preprint arXiv:2609.26951},
  year={2026}
}

@inproceedings{
gasparin2025improving,
title={Improving the Statistical Efficiency of Cross-Conformal Prediction},
author={Matteo Gasparin and Aaditya Ramdas},
booktitle={Forty-second International Conference on Machine Learning},
year={2025},
url={https://openreview.net/forum?id=mxNEWzqXFH}
}

@article{quenouille1956notes,
  title={Notes on bias in estimation},
  author={Quenouille, Maurice H},
  journal={Biometrika},
  volume={43},
  number={3/4},
  pages={353--360},
  year={1956},
  publisher={JSTOR}
}

@article{tukey1958bias,
  title={Bias and confidence in not quite large samples},
  author={Tukey, John},
  journal={Ann. Math. Statist.},
  volume={29},
  pages={614},
  year={1958}
}

@article{xu2026aggregating,
  title={Aggregating conformal prediction sets via $\alpha$-allocation},
  author={Xu, Congbin and Yu, Yue and Wang, Zhaojun and Zou, Changliang and Ren, Haojie},
  journal={Biometrika},
  pages={asag048},
  year={2026},
  publisher={Oxford University Press}
}

@article{gasparin2025combining,
  title={Combining exchangeable p-values},
  author={Gasparin, Matteo and Wang, Ruodu and Ramdas, Aaditya},
  journal={Proceedings of the National Academy of Sciences},
  volume={122},
  number={11},
  pages={e2410849122},
  year={2025},
  publisher={National Academy of Sciences}
}

@article{bates2023testing,
  title={Testing for outliers with conformal p-values},
  author={Bates, Stephen and Cand{\`e}s, Emmanuel and Lei, Lihua and Romano, Yaniv and Sesia, Matteo},
  journal={The Annals of Statistics},
  volume={51},
  number={1},
  pages={149--178},
  year={2023},
  publisher={Institute of Mathematical Statistics}
}

@article{gazin25,
    author = {Gazin, Ulysse and Heller, Ruth and Marandon, Ariane and Roquain, Etienne},
    title = {Selecting informative conformal prediction sets with false coverage rate control},
    journal = {Journal of the Royal Statistical Society Series B: Statistical Methodology},
    volume = {87},
    number = {4},
    pages = {909-929},
    year = {2025},
    month = {09},
    issn = {1369-7412},
    doi = {10.1093/jrsssb/qkae120},
    url = {https://doi.org/10.1093/jrsssb/qkae120},
    eprint = {https://academic.oup.com/jrsssb/article-pdf/87/4/909/62430728/qkae120.pdf},
}

\newpage
\appendix
\section{Cross-conformal prediction and p$^*$-values}\label{app:cv}

The leave-one-out construction underlying Jackknife+ is a special case of $K$-fold cross-validation. Taking $K=n$ folds, each containing a single observation, the cross-conformal set introduced in \cite{vovk2015cross} and defined below reduces to the leave-one-out cross-conformal set $\wc^{\mathrm{LOO}}_{n,\alpha}(X_{n+1})$, and its ``interval counterpart'', the CV+ interval of \citet{barber2021}, reduces to the Jackknife+ interval in \eqref{eq:j+}. We show that the p$^*$-value perspective of Section~\ref{sec:j+main} extends to $K$-fold cross-conformal prediction, and we relate the resulting guarantees to those available in the literature.
 
As in Section~\ref{sec:j+main}, we observe $(X_1,Y_1),\dots,(X_n,Y_n)$ and we want to construct a predictive set that contains the observation $Y_{n+1}$ given observed $X_{n+1}$. Cross-conformal prediction divides the $n$ training data points into $K\!\ge\! 2$ folds $I_1,\dots,I_K$ of size $m$ (i.e., we assume that $n=mK$), and for each $k$, the data points in $I_k$ act as calibration set while the model is trained on $[n]\setminus I_k$. The cross-conformal set is defined as
\[
\wc^\cc_{n,\alpha}(X_{n+1})=\left\{y \in \mathcal Y: \sum_{k=1}^K \sum_{i \in I_k} \ind\left\{s((X_{n+1}, y); \D_{[n]\setminus I_k}) > s(Z_i; \D_{[n]\setminus I_k})\right\} < (1-\alpha)(n+1)\right\},
\]
where, for any set $I$, $\D_{I}$ contains observations $\{Z_{i}\}_{i\in I}$.
 
We see that the set $\wc^\cc_{n,\alpha}(X_{n+1})$ can be written in terms of p$^*$-values. We first define the p$^*$-value in this situation.
\begin{theorem}\label{thm:pval2}
    Let $Z_1,\dots,Z_{n+m}$ be exchangeable data points, where $Z_{n+2},\dots,Z_{n+m}$ are auxiliary points that are never observed, and let $s:\mathcal{Z}\times\cup_{d\geq 1}\mathcal{Z}^d\to\mathbb{R}$ be a measurable scoring function satisfying \eqref{eq:score_fun}. Define
    \[
    p(y)= \frac{m+\sum_{k=1}^K\sum_{i\in I_k} \ind\{s(Z_i;\D_{[n]\setminus I_k}) \ge s((X_{n+1},y);\D_{[n]\setminus I_k})\}}{n+m},
    \]
    then
    $$p(Y_{n+1}) \le_{\dcx} \unif\left(\left\{\frac{1}{K+1},\dots,1\right\}\right).$$
    In particular, $p(Y_{n+1})$ is a p$^*$-value.
\end{theorem}
For $K=n$, so that $m=1$, the statistic $p(y)$ coincides with the one in Theorem~\ref{thm:pval}, the auxiliary points are not needed, and Theorem~\ref{thm:pval2} reduces to Theorem~\ref{thm:pval}.
 
Simple algebra shows that the cross-conformal set is a threshold rule on $p(y)$:
\begin{equation}\label{eq:cc_pstar}
\wc^\cc_{n,\alpha}(X_{n+1}) = \left\{ y\in\mathcal Y : p(y) > \tilde\alpha \right\},
\qquad
\tilde\alpha = \alpha + (1-\alpha)\,\frac{1-m^{-1}}{K+1}.
\end{equation}
The coverage guarantee of $\wc^\cc_{n,\alpha}(X_{n+1})$ follows immediately.
\begin{corollary}\label{cor:pval2}
    Let $Z_1,\dots,Z_{n+m}$ be exchangeable data points, where $Z_{n+2},\dots,Z_{n+m}$ are auxiliary points that are never observed, and let $s:\mathcal{Z}\times\cup_{d\geq 1}\mathcal{Z}^d\to\mathbb{R}$ be a measurable scoring function satisfying \eqref{eq:score_fun}. Then,
    \[
    \pr\left\{Y_{n+1} \in \wc^\cc_{n,\alpha}(X_{n+1}) \right\} \ge 1-2\tilde\alpha = 1-2\alpha-2(1-\alpha)\frac{1-m^{-1}}{K+1}.
    \]
\end{corollary}
For $K=n$ we have $\tilde\alpha=\alpha$, and Corollary~\ref{cor:pval2} recovers Corollary~\ref{cor:coverage}. The bound coincides with the one obtained by \cite[Theorem 6.2]{angelopoulos2024book} through a tournament-counting argument; here it follows from the p$^*$-value property of $p(Y_{n+1})$.
\begin{remark}
Corollary~\ref{cor:pval2} only uses the fact that $p(Y_{n+1})$ is a p$^*$-value. Since Theorem~\ref{thm:pval2} shows that $p(Y_{n+1})\le_{\mathrm{dcx}}\mathrm{Unif}(\{\frac{1}{K+1},\dots,1\})$, which is slightly stronger because of the difference between the discrete uniform
distribution and $\mathrm{Unif}(0,1)$, the guarantee can be strengthened slightly. As noted by \citet{cheng2026rolling}, this domination implies $\mathbb{P}\{p(Y_{n+1})\le a\}\le\big(2a-\frac{1}{K+1}\big)_+$ for every $a$, and consequently \[
\mathbb{P}\big\{Y_{n+1}\in \widehat C^{\mathrm{cc}}_{n,\alpha}(X_{n+1})\big\}
\ge 1-\Big(2\tilde\alpha-\frac{1}{K+1}\Big)_+ .
\]
This improves the bound of \cite{angelopoulos2024book} by $1/(K+1)$ and is never worse than the bound in \citet[][Theorem 4 (b)]{barber2021}. For $K=n$, the same argument applied to Theorem~\ref{thm:pval} gives $\pr\{Y_{n+1}\in\widehat C^{\mathrm{LOO}}_{n,\alpha}(X_{n+1})\} \ge 1-\big(2\alpha-\frac{1}{n+1}\big)_+$, slightly sharper than Corollary~\ref{cor:coverage}.
\end{remark}

A different guarantee for cross-conformal prediction was established by \citet{vovk2018}; see also \citet{barber2021} and \citet{gasparin2025improving}. For $k\in[K]$, define the fold-wise conformal p-value
\[
P_k(y) = \frac{1+\sum_{i\in I_k}\ind\{s(Z_i;\D_{[n]\setminus I_k}) \ge s((X_{n+1},y);\D_{[n]\setminus I_k})\}}{m+1}.
\]
Since the model is trained on $[n]\setminus I_k$ only, the scores of the points in $I_k\cup\{n+1\}$ are exchangeable and $P_k(Y_{n+1})$ is a p-value. A point $y$ belongs to the cross-conformal set if and only if
\begin{equation}\label{eq:cc_vovk}
\frac{1}{K}\sum_{k=1}^K P_k(y) > \alpha' , \qquad \alpha' := \alpha+(1-\alpha)\frac{K-1}{n+K}.
\end{equation}
The p-values $P_1(Y_{n+1}),\dots,P_K(Y_{n+1})$ are dependent, but their average is a p-value up to a factor of two \citep{ruschendorf1982,vovk2020}.
Hence
\begin{equation}\label{eq:vovk_bound}
\pr\left\{Y_{n+1} \in \wc^\cc_{n,\alpha}(X_{n+1}) \right\} \ge 1-2\alpha' = 1-2\alpha-2(1-\alpha)\frac{K-1}{n+K},
\end{equation}
and, combining \eqref{eq:vovk_bound} with Corollary~\ref{cor:pval2},
\begin{equation}\label{eq:cc_combined}
\pr\left\{Y_{n+1} \in \wc^\cc_{n,\alpha}(X_{n+1}) \right\} \ge 1-2\alpha-2(1-\alpha)\min\left\{\frac{K-1}{n+K},\frac{m-1}{n+m}\right\}.
\end{equation}
The two representations \eqref{eq:cc_pstar} and \eqref{eq:cc_vovk} describe the same set through two different p$^*$-values: the first exploits symmetry across folds while the second across observations inside the folds. The bound in \eqref{eq:vovk_bound} is close to $1-2\alpha$ when $K\ll n$ (e.g., $K=5$ or $K=10$) and becomes uninformative as $K$ approaches $n$, whereas Corollary~\ref{cor:pval2} reduces to Corollary \ref{cor:coverage} at $K=n$ and deteriorates as $m$ grows.
 
\subsection{Randomized cross-conformal prediction}

\citet{gasparin2025improving} showed that cross-conformal sets can be shrunk through randomization, using the representation~\eqref{eq:cc_vovk}: since the average of arbitrarily dependent p-values multiplied by $2/(2-U_0)$, with $U_0 \sim \mathrm{Unif}(0,1)$ independent of the data, is still a p-value \citep{gasparin2025combining}, the set 
\[
\left\{ y \in \mathcal{Y} : \frac{1}{K}\sum_{k=1}^{K} P_k(y) > \alpha'(2-U_0) \right\}
\]
is contained in $\widehat{C}^{\mathrm{cc}}_{n,\alpha}(X_{n+1})$ and has coverage at least $1-2\alpha'$. As for~\eqref{eq:vovk_bound}, this guarantee is informative when $K \ll n$, but it becomes vacuous as $K$ approaches $n$. In particular, in the leave-one-out case $K=n$ the randomized set of \citet{gasparin2025improving} is still well defined, but no coverage guarantee is available for it.

The p$^*$-value representation \eqref{eq:cc_pstar} fills this gap. For $K=n$, randomizing the threshold of $p(y)$ with $V=\alpha(2-U_0)\sim\mathrm{Unif}(\alpha,2\alpha)$ gives exactly the set of Proposition~\ref{prop:loov}, which is contained in the Jackknife+ set and retains the full $1-2\alpha$ guarantee. By contrast, randomizing the average of the fold-wise p-values in \eqref{eq:cc_vovk}, as in \cite{gasparin2025improving}, yields a different set whose guarantee is vacuous in this regime. For general $K$, the same construction applies with $\alpha$ replaced by $\tilde\alpha$.

\section{Weighted combination of Jackknife+ prediction sets}\label{sec:wmerg}
In this section, we extend the results of Section~\ref{sec:merg} to the case in which the scoring functions are given different importance. Specifically, let $w_1,\dots,w_m$ be fixed weights, chosen independently of the data, such that
\begin{equation}\label{eq:weights}
    w_j \ge 0, \quad \sum_{j=1}^m w_j = 1, \quad j \in [m].
\end{equation}
The weighted merged LOO set is defined as
\begin{equation}\label{eq:wloo}
    \wc^{\loo,w}_{n,\alpha}(X_{n+1})=\left\{y \in \mathcal{Y}: \sum_{j=1}^m w_j\, \frac{1+\sum_{i=1}^n \ind\{s_j(Z_i;\Zmi) \ge s_j((X_{n+1},y);\Zmi)\}}{n+1} > \alpha\right\}.
\end{equation}
The next theorem shows that the set in \eqref{eq:wloo} has coverage at least $1-2\alpha$.
\begin{theorem}\label{thm:covmw}
    Let $Z_1,\dots,Z_{n+1}$ be exchangeable data points, let $s_j:\mathcal{Z}\times\cup_{d\geq 1}\mathcal{Z}^d\to\mathbb{R}$, $j=1,\dots,m$, be measurable scoring functions satisfying \eqref{eq:score_fun}, and let $w_1,\dots,w_m$ be weights satisfying \eqref{eq:weights}. Then,
    \[
        \mathbb P\left\{Y_{n+1}\in\wc^{\loo,w}_{n,\alpha}(X_{n+1})\right\}\geq 1-2\alpha.
    \]
\end{theorem}
The case $w_j = 1/m$, $j \in [m]$, recovers the set in \eqref{eq:mloo}. To connect the weighted set to the Jackknife+ construction, we introduce a weighted version of the quantile. Given $a_1,\dots,a_k \in \mathbb{R}$ and weights $\nu = (\nu_1,\dots,\nu_k)$ such that $\nu_i \ge 0$ for all $i \in [k]$ and $\sum_{i=1}^k \nu_i = 1$, define
\[
    \Q_\nu(\{a_i\}_{i=1}^k; \tau) = \inf\left\{t \in \mathbb{R} : \sum_{i=1}^k \nu_i\, \ind\{a_i \le t\} \ge \tau\right\}, \qquad \inf \emptyset = +\infty.
\]
The weighted merged Jackknife+ interval is then defined as
\begin{equation}\label{eq:wjp}
\begin{split}
    \wc^{\mathrm{J+},w}_{n,\alpha}(X_{n+1}) = \Bigg[ & -\Q_\nu\left(-\left\{\hat\mu_{-i,j}(X_{n+1}) - s^{\loo}_{i,j}\right\}_{i\in[n],\,j\in[m]};\,(1-\alpha)(1+1/n)\right), \\
    & \Q_\nu\left(\left\{\hat\mu_{-i,j}(X_{n+1}) + s^{\loo}_{i,j}\right\}_{i\in[n],\,j\in[m]};\,(1-\alpha)(1+1/n)\right)\Bigg],
\end{split}
\end{equation}
where $\Q_\nu$ is applied to the $nm$ values indexed by $(i,j)$, with weights $\nu_{ij} = w_j/n$. 
\begin{proposition}\label{prop:wjp}
    Let  $Z_1,\dots,Z_{n+1}$ be exchangeable data points, let $\mathcal Y = \mathbb R$, and let $s_j:\mathcal{Z}\times\cup_{d\geq 1}\mathcal{Z}^d\to\mathbb{R}$, $j=1,\dots,m$, be measurable scoring functions defined as $s_j(z;\D)=|y-\hat\mu_j(x;\D)|$, where $\hat\mu_j$ is a regression algorithm that does not depend on the order of the data points in $\D$, and let $w_1,\dots,w_m$ be weights satisfying \eqref{eq:weights}. Then,
    \[
        \wc^{\loo,w}_{n,\alpha}(X_{n+1}) \subseteq \wc^{\mathrm{J+},w}_{n,\alpha}(X_{n+1}),
    \]
    and
    \[
        \mathbb P\left\{Y_{n+1}\in\wc^{\mathrm{J+},w}_{n,\alpha}(X_{n+1})\right\}\geq 1-2\alpha.
    \]
\end{proposition}
We remark that the weights $w_1,\dots,w_m$ must either be fixed in advance or be chosen independently of the data. Moreover, the randomized constructions of Section~\ref{sec:merg} extend directly to the weighted setting: replacing $\alpha$ with $U$ or $V$ in \eqref{eq:wjp} yields the intervals $\wc^{\mathrm{J+},w}_{n,U}(X_{n+1})$ and $\wc^{\mathrm{J+},w}_{n,V}(X_{n+1})$, which enjoy the same guarantees as their unweighted counterparts.

\section{Proofs of the results}\label{sec:proof}
\begin{proof}[Proof of Theorem \ref{thm:pval}]
   Let $\Zmij:=\{Z_\ell\}_{\ell \in [n+1] \setminus \{i,j\}}$ be the dataset containing the training and test points with observations $i$ and $j$ removed. We define the $(n+1)\times(n+1)$ comparison  matrix, with elements
   $$
   A_{ij}=\begin{cases}
   \ind\{s(Z_i;\Zmij) \ge s(Z_j;\Zmij)\}, &i\neq j\\
   0, & i=j
   \end{cases},
   $$
   with $i,j \in[n+1]$. For $j\in[n+1]$, let $d_j= \sum_{i = 1}^{n+1} A_{ij}$ and 
   $$
    P_j = \frac{1 + d_j}{n+1}.
   $$
   It is easy to see that $P_{n+1}=p(Y_{n+1})$. In addition, for any $i\neq j$, we have $A_{ij}+A_{ji} \ge 1$.
   Let $S \subseteq[n+1]$ be any subset of $[n+1]$ such that $|S|=k$, where $|\cdot|$ denotes the cardinality of the set. Then,
   \[
   \sum_{j \in S} d_j = \sum_{j\in S} \sum_{i = 1}^{n+1} A_{ij} \ge \sum_{j\in S} \sum_{i \in S} A_{ij} = \sum_{i,j \in S, i<j} (A_{ij} + A_{ji})  \ge \binom{k}{2},
   \]
   this is essentially a consequence of the tournament Lemma in \cite{angelopoulos2024book}.
   Fix $t \ge 0$, and define 
   \[
   S_t=\{j \in [n+1]: P_j < t\}, \quad k=|S_t|.
   \]
   In particular, $S_t$ contains the indeces in $[n+1]$ that contribute to $(t-P_j)_+$. Then,
   \begin{equation*}
    \begin{split}
    \frac{1}{n+1} \sum_{j=1}^{n+1} (t-P_j)_+ &= \frac{1}{n+1} \sum_{j \in S_t} \left(t - \frac{1+d_j}{{n+1}}\right) \\
    &= \frac{kt}{{n+1}} - \sum_{j \in S_t}\frac{1+d_j}{(n+1)^2}\\
    &\le \frac{1}{n+1}\left(tk - \frac{(k+1)k}{2({n+1})} \right)\\
    &= \frac{1}{n+1}\left(tk - \sum_{j=1}^k \frac{j}{n+1}\right)\\
    &= \frac{1}{n+1}\sum_{j=1}^k \left(t-\frac{j}{n+1}\right)\\
    &\le \frac{1}{n+1}\sum_{j=1}^k \left(t-\frac{j}{n+1}\right)_+\\
    &\le \frac{1}{n+1}\sum_{j=1}^{n+1} \left(t-\frac{j}{n+1}\right)_+,
    \end{split}
   \end{equation*}
   where the last inequality holds since a positive term can only increase the sum. We note that 
   $$\frac{1}{n+1}\sum_{j=1}^{n+1} \left(t-\frac{j}{n+1}\right)_+=\Ev[(t-W)_+],$$
   where $W$ is distributed as $\unif\left(\left\{\frac{1}{n+1},\dots,1\right\}\right)$. Taking expectations on both sides, we obtain
   \[
   \Ev\left[\frac{1}{n+1} \sum_{j=1}^{n+1} (t-P_j)_+\right] \le \Ev[(t-W)_+].
   \]
   
   It remains to prove that 
   \[
   \Ev\left[\frac{1}{n+1} \sum_{j=1}^{n+1} (t-P_j)_+\right] = \Ev\left[ (t-P_{n+1})_+\right].
   \]
   We first prove that $P_1,\dots,P_{n+1}$ are exchangeable. For any dataset \(\D=(z_1,\ldots,z_{n+1})\), write \(A(\D)\) for its comparison matrix and
    \[
    d_j(\D)=\sum_{i=1}^{n+1}A_{ij}(\D).
    \]
    Let \(\pi\) be any permutation of \([n+1]\), and define
    \[
    \D^\pi=(z_{\pi(1)},\ldots,z_{\pi(n+1)}).
    \]
    By symmetry of \(s\) with respect to the training dataset,
    \[
    A_{ij}(\D^\pi)=A_{\pi(i),\pi(j)}(\D)
    \qquad\text{for all }i,j\in[n+1].
    \]
    For \(i\ne j\), this follows because the corresponding training datasets differ only by a permutation; for \(i=j\), both entries are zero. Consequently,
    \[
    d_j(\D^\pi)
    =
    \sum_{i=1}^{n+1}A_{\pi(i),\pi(j)}(\D)
    =
    d_{\pi(j)}(\D).
    \]
    Hence the transformation $G(\D)=(d_1(\D),\ldots,d_{n+1}(\D))$ satisfies
    \[
    G(\D^\pi)=G(\D)^\pi,
    \]
    where \(G(\D)^\pi=(d_{\pi(1)}(\D),\ldots,d_{\pi(n+1)}(\D))\).
   As a consequence of Theorem 3 in \cite{kuchibhotla2020}, \(G\) therefore preserves exchangeability. Since \(Z_1,\ldots,Z_{n+1}\) are exchangeable, so are \(d_1,\ldots,d_{n+1}\) and \(P_1,\ldots,P_{n+1}\) (one-to-one transformations). Now, exchangeability implies
   \[
   \Ev\left[\frac{1}{n+1} \sum_{j=1}^{n+1} (t-P_j)_+\right] = \frac{1}{n+1} \sum_{j=1}^{n+1} \Ev[(t-P_j)_+]=  \frac{1}{n+1} \sum_{j=1}^{n+1} \Ev[(t-P_{n+1})_+]=\Ev\left[ (t-P_{n+1})_+\right].
   \]
   
   Theorems 4.A.1 and 4.A.2 in \cite{shaked2007stochastic} complete the first part of the proof, since the inequality $\Ev[(t-P_{n+1})_+] \le \Ev[(t-W)_+]$, for all $t$ (trivial for $t<0$), implies $P_{n+1} \le_{\dcx} W$.
   
   The last assertion follows by transitivity of the decreasing convex order, since
    \[
    \unif\left(\left\{\frac{1}{n+1},\dots,1\right\}\right)
    \le_{\dcx} \unif(0,1).
    \]
\end{proof}

\begin{proof}[Proof of Corollary \ref{cor:coverage}]
    By definition,
    \[
    Y_{n+1} \notin \wc_{n,\alpha}^\loo(X_{n+1}) \iff p(Y_{n+1}) \le \alpha.
    \]
    Theorem \ref{thm:pval} along with the fact that a p$^*$-value is a p-value up to a factor of two completes the proof.
\end{proof}

\begin{lemma}\label{lemma:dcxu}
    Let $W \sim \unif\bigl(\{\frac{1}{n+1}, \frac{2}{n+1}, \dots, 1\}\bigr)$ and let $P \le_{\text{dcx}} W$.
    Let $\alpha \in [\frac{1}{n+1}, \frac12]$, set $B= \lfloor 2\alpha(n+1) \rfloor$ and $b= \frac{B}{n+1}$,
    and let $U \sim \unif\bigl(\frac{1}{n+1}, b\bigr)$ be independent of $P$. Then $\pr(P \le U) \le \alpha$.
\end{lemma}
\begin{proof}
    Since $\alpha \geq \frac{1}{n+1}$, we have $B \geq 2$, so $b > \frac{1}{n+1}$ and $U$ is well defined.
    Let $g(x) = \pr(U \ge x)$ be the survival function of $U$,
    \[
    g(x)=\begin{cases}
        1, & x \le \frac{1}{n+1},\\
        \dfrac{b-x}{b-\frac{1}{n+1}}, & \frac{1}{n+1} < x \le b,\\
        0, & x>b,
    \end{cases}
    \]
    and let $h(x) = \frac{(b-x)_+}{b-\frac{1}{n+1}}$. The function $h$ is decreasing and convex,coincides with $g$ for $x \geq \frac{1}{n+1}$, and is larger than $1$ for $x < \frac{1}{n+1}$;
    hence $g \le h$. Since $U$ is independent of $P$, and by the definition of $\le_{\text{dcx}}$,
    \[
    \pr(P \le U) = \Ev[g(P)] \le \Ev[h(P)] \le \Ev[h(W)].
    \]
    It remains to compute $\Ev[h(W)]$. Since $h\bigl(\frac{i}{n+1}\bigr) = \frac{(B-i)_+}{B-1}$ and $B \le n+1$,
    \[
    \Ev[h(W)] = \frac{1}{n+1} \sum_{i=1}^{B} \frac{B-i}{B-1}
              = \frac{1}{n+1}  \frac{1}{B-1}  \frac{B(B-1)}{2}
              = \frac{b}{2} \le \alpha,
    \]
    where the last inequality holds because $B \le 2\alpha(n+1)$.
\end{proof}
\begin{proof}[Proof of Proposition \ref{prop:loou}]
    By definition,
    \[
    Y_{n+1} \notin \wc^{\loo}_{n,U}(X_{n+1}) \iff p(Y_{n+1}) \le U.
    \]
    Since $p(Y_{n+1}) \le_{\textrm{dcx}} \unif(\{\frac{1}{n+1},\dots,1\})$,  the result follows immediately from Lemma \ref{lemma:dcxu}. 
\end{proof}

\begin{lemma}\label{lemma:forpr}
    Let $P$ be a p$^{*}$-value and let $V\sim \unif(\alpha,2\alpha)$ independent of $P$ with $\alpha \in (0, 1/2]$, then
    $$\pr(P \le V) \le 2\alpha.$$
\end{lemma}
\begin{proof}
    By direct calculation
    \[
    \begin{split}
    \pr(P\le V)&=\Ev[\pr(P \le V \mid P)]= \Ev\left[\ind\{P\le \alpha\}+ \frac{2\alpha-P}{\alpha} \ind\{P \in (\alpha,2\alpha)\}\right] \le \frac{1}{\alpha}\Ev\left[(2\alpha-P)_+\right]\\
    &\le \frac{1}{\alpha} \int_0^1 (2\alpha-u)_+ du= 2\alpha,
    \end{split}
    \]
    for all $\alpha \in (0, 1/2]$, where the second inequality holds since $x \mapsto (2\alpha-x)_+$ is a decreasing convex function.
    
    As an alternative proof, Theorem~4.1 in \cite{wang2024testing} shows that any p$^*$-value can be written as the arithmetic average of three p-values. Moreover, by Theorem~6.3 in \cite{gasparin2025combining}, the average of p-values, multiplied by $2/(2-U_0)$, is itself a p-value, where $U_0 \sim \unif(0,1)$ is independent of the p-values. Hence
\[
\pr\bigl(P \le \alpha(2-U_0)\bigr) = \pr\!\left(\frac{2P}{2-U_0} \le 2\alpha\right) \le 2\alpha .
\]
The proof is completed by noting that $\alpha(2-U_0) \sim \unif(\alpha, 2\alpha)$, so that $\alpha(2-U_0)$ has the same distribution as $V$, and therefore $\pr(P \le V) \le 2\alpha$.
\end{proof}

\begin{proof}[Proof of Proposition \ref{prop:loov}]
    By definition,
\[
Y_{n+1} \notin \wc^{\loo}_{n,V}(X_{n+1}) \iff p(Y_{n+1}) \le V.
\]
Let $P = p(Y_{n+1})$. Since $P$ is a p$^{*}$-value, Lemma~\ref{lemma:forpr} yields $\pr(P \le V) \le 2\alpha$ for all $\alpha \in (0, 1/2]$. For the last statement, suppose that $y \in \wc_{n,V}^{\loo}(X_{n+1})$, that is, $p(y) > V$. Since $V \ge \alpha$ almost surely, it follows that $p(y) > \alpha$, and hence $y \in \wc_{n,\alpha}^{\loo}(X_{n+1})$.
\end{proof}

\begin{proof}[Proof of Proposition \ref{prop:jpp}]
    Let $u$ be a realization of $U$. We follow the same arguments as in Proposition 6.7 in \cite{angelopoulos2024book}.
    If $y \notin \wc_{n,u}^{\jp}(X_{n+1})$, then either $y$ lies above the right endpoint of the interval or below the left endpoint of the interval. Assume 
    \[
    y > \Q(\{\hat\mu_{-i}(X_{n+1}) + s_i^\loo\}_{i \in [n]}; (1-u)(1+1/n)),
    \]
    then 
    \[
    \sum_{i=1}^n \ind\{y > \hat\mu_{-i}(X_{n+1})+s_i^\loo \} \ge (1-u)(n+1).
    \]
    For any $i \in [n]$,
    \[
    y > \hat\mu_{-i}(X_{n+1}) + s_i^\loo \implies |y-\hat\mu_{-i}(X_{n+1})| > s_i^\loo \iff s((X_{n+1},y); Z_{-i}) > s((X_{i},Y_{i});Z_{-i}).
    \]
    Combining the last two equations
    \[
    \sum_{i=1}^n \ind\{s((X_{n+1},y);Z_{-i})>s(Z_i;Z_{-i})\} \ge (1-u)(n+1).
    \]
    The case where $y$ lies below the left endpoint of the interval is symmetric and can be proved analogously. As a consequence, we have $y \notin \wc_{n,u}^\loo(X_{n+1})$. Since $u$ is a realization of a uniform random variable in $(\frac{1}{n+1},\frac{\lfloor 2\alpha(n+1)\rfloor}{n+1})$, Proposition \ref{prop:loou} gives the guarantee
    \[
    \pr\left\{Y_{n+1} \in \wc^\jp_{n,U}(X_{n+1})\right\}\ge \pr\left\{Y_{n+1} \in \wc^\loo_{n,U}(X_{n+1})\right\} \ge 1-\alpha.
    \]
    The case $\wc^\jp_{n,V}(X_{n+1})$ with $V \sim \unif(\alpha,2\alpha)$ can be proved analogously. In addition, since $V\ge\alpha$ a.s., $y \in \wc^\jp_{n,V}(X_{n+1})$ implies that $y \in \wc^\jp_{n,\alpha}(X_{n+1})$.
\end{proof}

\begin{proof}[Proof of Theorem \ref{thm:covm}]
Define the conformal p$^*$-value for the $j$-th scoring function as
\[
P_j(y)=\frac{1+\sum_{i=1}^n \ind\{s_j(Z_i;\Zmi) \ge s_j((X_{n+1},y);\Zmi)\}}{n+1}.
\]
It is easy to see that
\[
Y_{n+1} \notin \wc^{\loo,m}_{n,\alpha}(X_{n+1}) \iff \frac{1}{m}\sum_{j=1}^m P_j(Y_{n+1}) \le \alpha.
\]
From Theorem \ref{thm:pval} we have that $P_j(Y_{n+1}), j=1,\dots,m,$ is a p$^*$-value. 
Since the average of p$^*$-values is still a p$^*$-value (\citet[][Proposition 3.3]{wang2024testing}; see also Lemma \ref{lemma:dcx-avg}), we have 
\[
\pr\left(\frac1m\sum_{j=1}^m P_j(Y_{n+1}) \le \alpha\right) \le 2\alpha,
\]
by the properties of p$^*$-values.
\end{proof}

\begin{proof}[Proof of Proposition \ref{prop:j+m}]
    We follow similar arguments as in Proposition 6.7 in \cite{angelopoulos2024book}. If $y \notin \wc_{n,\alpha}^{\jp,m}(X_{n+1})$, then either $y$ lies above the right endpoint of the interval or below the left endpoint of the interval. Assume 
    \[
    y > \Q\left(\{\hat\mu_{-i,j}(X_{n+1}) + s_{i,j}^\loo\}_{i \in [n], j \in [m]}; (1-\alpha)(1+1/n)\right),
    \]
    then 
    \[
    \sum_{j=1}^m\sum_{i=1}^n \ind\{y > \hat\mu_{-i,j}(X_{n+1})+s_{i,j}^\loo \} \ge m(1-\alpha)(n+1).
    \]
    For any $i \in [n], j \in [m]$,
    \[
    y > \hat\mu_{-i,j}(X_{n+1}) + s_{i,j}^\loo \implies |y-\hat\mu_{-i,j}(X_{n+1})| > s_{i,j}^\loo \iff s_j((X_{n+1},y); Z_{-i}) > s_j((X_{i},Y_{i});Z_{-i}).
    \]
    Combining the last two equations, we have
    \[
    \frac1m\sum_{j=1}^m \frac{1+\sum_{i=1}^n\ind\{s_j((X_{n+1},y);Z_{-i})\le s_j(Z_i;Z_{-i})\}}{n+1} \le \alpha.
    \]
    The case where $y$ lies below the left endpoint of the interval is symmetric and can be proved analogously. As a consequence, we have $y \notin \wc_{n,\alpha}^{\loo,m}(X_{n+1})$. The coverage guarantee follows immediately from Theorem \ref{thm:covm}.
\end{proof}

\begin{proof}[Proof of Theorem \ref{thm:pval2}]
    Consider extra (oracle) test points $Z_{n+2},\dots,Z_{n+m}$ such that $Z_1,\dots,Z_{n+m}$ are exchangeable. Let $\sigma:[n+m]\to[K+1]$ be the function that maps each observation to its fold (by definition the test points are in the last fold, $I_{K+1}=\{n+1,\dots,n+m\}$). Define the $[n+m]\times[n+m]$ matrix, with elements
\[
A_{ij}=
\begin{cases}
\ind\left\{s\bigl(Z_i;\mathcal D_{[n+m]\setminus(I_{\sigma(i)}\cup I_{\sigma(j)})}\bigr)\ge s\bigl(Z_j;\mathcal D_{[n+m]\setminus(I_{\sigma(i)}\cup I_{\sigma(j)})}\bigr)\right\}, & \sigma(i)\neq\sigma(j)\\[2pt]
0, & \sigma(i)=\sigma(j)
\end{cases}
\]
where $s(\cdot;\mathcal D_{[n+m]\setminus(I_{\sigma(i)}\cup I_{\sigma(j)})})$ is the score obtained using the observations in $[n+m]\setminus(I_{\sigma(i)}\cup I_{\sigma(j)})$. In words, the matrix compares the scores only if the data points are in different folds. Let $d_j=\sum_{i=1}^{n+m}A_{ij}$ and $P_j=\frac{m+d_j}{m+n}$, for $j\in[m+n]$. In particular, we have that $p(Y_{n+1})=P_{n+1}$ and, by definition, $A_{ij}+A_{ji}\ge1$, when $\sigma(i)\neq\sigma(j)$.

Let $S$ be any subset of $[n+m]$, with $|S|=s$ and define $s_l=|S\cap I_l|$, $l\in[K+1]$. In addition, define $q=\lfloor s/m\rfloor$ and $r=s-qm$. Then, we follow similar lines as in Theorem~2.4, but noticing that a point can ``compete'' only against points in a different fold, so
\[
\sum_{j\in S}d_j=\sum_{j\in S}\sum_{i\in[n+m]}A_{ij}\ge\sum_{j\in S}\sum_{i\in S}A_{ij}=\sum_{j\in S}\sum_{i\in S,\,i<j}\bigl(A_{ij}+A_{ji}\bigr)\ge\frac12\left(s^2-\sum_{l=1}^{K+1}s_l^2\right).
\]
The term $\sum_{l=1}^{K+1}s_l^2$ is maximized when the points in $S$ are distributed in the most concentrated manner (i.e., $q$ folds are filled with $m$ observations while the remaining $r$ observations pertain to another fold). Then,
\[
\sum_{j\in S}d_j\ge\frac12\left(s^2-qm^2-r^2\right).
\]
Fix $t\ge0$, and define
\[
S_t=\{j\in[n+m]:P_j<t\},\qquad s=|S_t|,
\]
in words, $S_t$ contains the indices in $[n+m]$ that contribute to $(t-P_j)_+$. Then,
\begin{align*}
\frac{1}{n+m}\sum_{j=1}^{n+m}(t-P_j)_+
&=\frac{1}{n+m}\sum_{j\in S_t}\left(t-\frac{m+d_j}{n+m}\right)\\
&=\frac{ts}{n+m}-\sum_{j\in S_t}\frac{m+d_j}{(n+m)^2}\\
&\le\frac{ts}{n+m}-\frac{ms}{(n+m)^2}-\frac{\left(s^2-qm^2-r^2\right)}{2(n+m)^2}\\
&=\frac{(qm+r)t}{m(K+1)}-\frac{s}{(K+1)^2m}-\frac12\,\frac{(qm+r)^2-m^2q-r^2}{(K+1)^2m^2}\\
&=\frac{qt}{K+1}+\frac{rt}{m(K+1)}-\frac{q}{(K+1)^2}-\frac{r}{(K+1)^2m}-\frac12\,\frac{q^2m^2+2qmr-m^2q}{(K+1)^2m^2}
\end{align*}
Let $\lambda=r/m\in[0,1)$, then it is possible to write
\begin{align*}
\frac{1}{n+m}\sum_{j=1}^{n+m}(t-P_j)_+
&\le\frac{q+\lambda}{K+1}t-\frac{1}{(K+1)^2}\left[q+\lambda+\frac{q(q-1)}{2}+q\lambda\right]\\
&=\frac{1}{K+1}\left[(q+\lambda)t-\frac{1}{K+1}\left(\frac{q(q+1)}{2}+\lambda(q+1)\right)\right]\\
&=\frac{1}{K+1}\left[\sum_{i=1}^{q}\left(t-\frac{i}{K+1}\right)+\lambda\left(t-\frac{q+1}{K+1}\right)\right]\\
&\le\frac{1}{K+1}\sum_{i=1}^{K+1}\left(t-\frac{i}{K+1}\right)_+,
\end{align*}
where the last inequality holds since $\lambda<1$ and $\lambda=0$ when $q=K+1$. We note that
\[
\frac{1}{K+1}\sum_{i=1}^{K+1}\left(t-\frac{i}{K+1}\right)_+=\mathbb E[(t-W)_+],
\]
with $W$ distributed as $\mathrm{Unif}(\{1/(K+1),\dots,1\})$.

Now, following \cite{barber2021}, let $\pi:[n+m]\to[n+m]$ be any permutation that preserves the equivalence relation induced by the folds: if $i,j\in I_k$ then $\pi(i),\pi(j)\in I_{k'}$, $k,k'\in[K+1]$. Since all folds have size $m$, such a $\pi$ maps each fold onto a fold, i.e., $\pi(I_k)=I_{k'}$. Note that $A$ can be written explicitly as a function of the data: $A=A(\mathcal D_{[n+m]})$ and given any dataset $\mathcal D=(z_\ell)_{\ell\in[n+m]}$, $A(\mathcal D)$ has entries
\[
A_{ij}=\ind\left\{s\bigl(z_i;\mathcal D_{[n+m]\setminus(I_k\cup I_{k'})}\bigr)\ge s\bigl(z_j;\mathcal D_{[n+m]\setminus(I_k\cup I_{k'})}\bigr)\right\},
\]
for $i\in I_k$, $j\in I_{k'}$, $k\neq k'$ and $A_{ij}=0$ otherwise. Now, define $A^\pi$ as the matrix $A$ with rows and columns permuted by $\pi$: $A^\pi_{ij}=A_{\pi(i),\pi(j)}$, and let $\mathcal D^\pi=(z_{\pi(1)},\dots,z_{\pi(n+m)})$. Then, it holds that
\[
A=A(\mathcal D_{[n+m]})\overset{d}{=}A(\mathcal D^\pi)=A^\pi
\]
where the first equality holds by the definition of $A$, the equality in distribution holds since $\mathcal D$ is assumed to be exchangeable; while since $s$ is symmetric and $\pi$ preserves the folds then $A(\mathcal D^\pi)=A^\pi$. Indeed, $i,j$ lie in the same fold if and only if $\pi(i),\pi(j)$ do, and for $i\in I_k$, $j\in I_{k'}$ with $k\neq k'$, the entry $A_{ij}(\mathcal D^\pi)$ compares $z_{\pi(i)}$ and $z_{\pi(j)}$ using the observations $\{z_{\pi(r)}:r\notin I_k\cup I_{k'}\}=\{z_r:r\notin\pi(I_k)\cup\pi(I_{k'})\}$, which are those used by $A_{\pi(i)\pi(j)}(\mathcal D)$, up to their order. Similarly, we have $d_j(\mathcal D^\pi)=\sum_{i=1}^{n+m}A_{\pi(i)\pi(j)}(\mathcal D)=d_{\pi(j)}(\mathcal D)$. Now, for $j\in[n+m]$, we can choose $\pi$ s.t.\ $\pi(n+1)=j$, then
\[
d_j(\mathcal D)=d_{\pi(n+1)}(\mathcal D)=d_{n+1}(\mathcal D^\pi)\overset{d}{=}d_{n+1}(\mathcal D)
\]
since $\mathcal D$ is exchangeable. Since $P_j$ is a function of $d_j$, $P_j\overset{d}{=}P_{n+1}$ and
\[
\mathbb E\left[\frac{1}{n+m}\sum_{j=1}^{n+m}(t-P_j)_+\right]=\frac{1}{n+m}\sum_{j=1}^{n+m}\mathbb E[(t-P_j)_+]=\mathbb E[(t-P_{n+1})_+].
\]
Theorems 4.A.1 and 4.A.2 in \cite{shaked2007stochastic}  complete the first part of the proof, since the inequality $\mathbb E[(t-P_{n+1})_+]\le\mathbb E[(t-W)_+]$, for all $t$ (trivial for $t<0$), implies $P_{n+1}\le_{\mathrm{dcx}}W$.

The last assertion follows by transitivity of the decreasing convex order, since
\[
\mathrm{Unif}\left(\left\{\frac{1}{K+1},\dots,1\right\}\right)\le_{\mathrm{dcx}}\mathrm{Unif}(0,1).
\]
\end{proof}
\begin{proof}[Proof of Corollary \ref{cor:pval2}]
    By definition,
    \[
    Y_{n+1} \notin \wc^{\cc}_{n,\alpha}(X_{n+1}) \iff \sum_{k=1}^K \sum_{i \in I_k} \ind\left\{s((X_{n+1}, Y_{n+1}); \D_{[n]\setminus I_k}) > s(Z_i; \D_{[n]\setminus I_k})\right\} \ge (1-\alpha)(n+1),
    \]
    simple algebra gives that is equivalent to
    \[
    \frac{m + \sum_{k=1}^K \sum_{i \in I_k} \ind\left\{s((X_{n+1}, Y_{n+1}); \D_{[n]\setminus I_k}) \le s(Z_i; \D_{[n]\setminus I_k})\right\}}{n+m} \le \alpha + (1-\alpha)\frac{1-m^{-1}}{K+1},
    \]
    that is $p(Y_{n+1})\le \alpha + (1-\alpha)\frac{1-m^{-1}}{K+1}$. The fact that a p$^{*}$-value is a p-value up to a factor of two completes the proof.
\end{proof}
\begin{lemma}\label{lemma:dcx-avg}
    Let $D$ be a random variable and let $P_1,\dots,P_m$ be (arbitrarily dependent) random variables such
    that $P_i \le_{\mathrm{dcx}} D$ for every $i$. Let $w_1,\dots,w_m \ge 0$ with $\sum_{i=1}^m w_i = 1$. Then
    \[
        P^w := \sum_{i=1}^m w_i P_i \le_{\mathrm{dcx}} D.
    \]
\end{lemma}
\begin{proof}
    We follow the same lines as in \citet[Proposition~3.3]{wang2024testing}, which is the case
    $D \sim \unif(0,1)$. Let $\varphi$ be decreasing and convex. By convexity of $\varphi$ and since
    $P_i \le_{\mathrm{dcx}} D$ for every $i$,
    \[
        \Ev\bigl[\varphi(P^w)\bigr]
        \le \Ev\Bigl[\sum_{i=1}^m w_i \varphi(P_i)\Bigr]
        = \sum_{i=1}^m w_i \Ev[\varphi(P_i)]
        \le \sum_{i=1}^m w_i \Ev[\varphi(D)]
        = \Ev[\varphi(D)]. \qedhere
    \]
\end{proof}
\begin{proof}[Proof of Theorem \ref{thm:covmw}]
Define the conformal p$^*$-value for the $j$-th scoring function as
\[
P_j(y)=\frac{1+\sum_{i=1}^n \ind\{s_j(Z_i;\Zmi) \ge s_j((X_{n+1},y);\Zmi)\}}{n+1}.
\]
It is easy to see that
\[
Y_{n+1} \notin \wc^{\loo,w}_{n,\alpha}(X_{n+1}) \iff \sum_{j=1}^m w_j P_j(Y_{n+1}) \le \alpha.
\]
From Theorem \ref{thm:pval} we have that $P_j(Y_{n+1}), j=1,\dots,m,$ is a p$^*$-value. Since p$^*$-values are closed under convex combination by the previous Lemma, then we have 
\[
\pr\left(\sum_{j=1}^m w_j P_j(Y_{n+1}) \le \alpha\right) \le 2\alpha.
\]
\end{proof}

\begin{proof}[Proof of Proposition \ref{prop:wjp}]
If $y \notin \wc_{n,\alpha}^{\jp,w}(X_{n+1})$, then either $y$ lies above the right endpoint of the interval or below the left endpoint of the interval. Assume 
    \[
    y > \Q_\nu\left(\{\hat\mu_{-i,j}(X_{n+1}) + s_{i,j}^\loo\}_{i \in [n], j \in [m]}; (1-\alpha)(1+1/n)\right),
    \]
    with $\nu_{ij}=w_j/n$. Then 
    \[
    \sum_{j=1}^m\sum_{i=1}^n \frac{w_{j}}{n}\ind\{y > \hat\mu_{-i,j}(X_{n+1})+s_{i,j}^\loo \} \ge (1-\alpha)(1+1/n).
    \]
    For any $i \in [n], j \in [m]$,
    \[
    y > \hat\mu_{-i,j}(X_{n+1}) + s_{i,j}^\loo \implies |y-\hat\mu_{-i,j}(X_{n+1})| > s_{i,j}^\loo \iff s_j((X_{n+1},y); Z_{-i}) > s_j((X_{i},Y_{i});Z_{-i}).
    \]
    Combining the last two equations, we have

    \begin{gather*}
    \sum_{j=1}^m\sum_{i=1}^n \frac{w_j}{n} \ind\{s_j((X_{n+1},y);Z_{-i})> s_j(Z_i;Z_{-i})\} \ge (1-\alpha)(1+1/n),\\
    1+ \sum_{j=1}^m \sum_{i=1}^n w_j \ind\{s_j((X_{n+1},y);Z_{-i})\le s_j(Z_i;Z_{-i})\} \le \alpha(n+1),\\
    \sum_{j=1}^m w_j \left(\frac{1+\sum_{i=1}^{n}\ind\{s_j((X_{n+1},y);Z_{-i})\le s_j(Z_i;Z_{-i})\}}{n+1}\right) \le \alpha.
    \end{gather*}
    The case where $y$ lies below the left endpoint of the interval is symmetric and can be proved analogously. As a consequence, we have $y \notin \wc_{n,\alpha}^{\loo,w}(X_{n+1})$. The coverage guarantee follows immediately from Theorem \ref{thm:covmw}.
\end{proof}
\end{document}